\documentclass[review]{elsarticle}

\usepackage{lineno,hyperref,amssymb}
\modulolinenumbers[5]    

\journal{Journal of \LaTeX\ Templates}

\usepackage{amssymb}
\usepackage{amsmath}
\usepackage{latexsym}
\usepackage{epsfig}
\usepackage{graphicx}
\usepackage{color}
\usepackage{fouridx}

\makeatletter

\renewcommand*{\p@subsection}{}

\renewcommand*{\p@subsubsection}{}
\makeatother

\newcommand{\clA}{\mathcal{A}}
\newcommand{\clB}{\mathcal{B}}

\newcommand{\clG}{\mathcal{G}}
\newcommand{\tlG}{\tilde{\mathcal{G}}}
\newcommand{\clD}{\mathcal{D}}
\newcommand{\mbfD}{\mathbf{D}}
\newcommand{\clH}{{\cal H}}
\newcommand{\clT}{{\cal T}}
\newcommand{\clE}{{\cal E}}
\newcommand{\clL}{\mathcal{L}}
\newcommand{\clM}{\mathcal{M}}
\newcommand{\clF}{\mathcal{F}}
\newcommand{\tP}{\tilde{P}}
\newcommand{\half}{\frac{1}{2}}

\newcommand{\vep}{\varepsilon}

\newcommand{\unicode}[1]{{}}

\newcommand{\pRL}{{\fourIdx{RL}{}{}{}\cal D}}

\newcommand{\pDC}{\fourIdx{C}{}{}{}{\cal D}}
\numberwithin{equation}{section}

\begin{document}

\begin{frontmatter}

\title{Fractional scaling and time crystal solution in quantum comb model}

\newcommand{\orcidauthorA}{0000-0002-7145-8428}

\author{Alexander Iomin}
\ead{iomin@g.technion.ac.il}
\address{Technion -- Israel Institute of Technology, Haifa, 32000, Israel}
\author{Alexander V. Milovanov}
\address{ENEA National Laboratory, Centro Ricerche Frascati, I-00044 Frascati, Rome, Italy}
\ead{alexander.milovanovn@enea.it}
\author{Trifce Sandev}
\address{Research Center for Computer Science and Information Technologies, \\
Macedonian Academy of Sciences and Arts, Bul. Krste Misirkov 2, 1000 Skopje, Macedonia \\ 
Institute of Physics, Faculty of Natural Sciences and Mathematics, \\
Ss. Cyril and Methodius University, Arhimedova 3, 1000 Skopje, Macedonia \\ 
and Department of Physics, Korea University, Seoul, Republic of Korea}
\ead{trifce.sandev@manu.edu.mk}

\begin{abstract}
Anomalous transport in a comb model in both classical diffusion and quantum mechanics 
is an issue of current research.
A comb model is a geometrically constrained transport model, such that the transport process 
(either diffusive or quantum mechanical) along the main axis (backbone) is coupled to the transport 
in fingers, the side branches of the comb. The topological interplay leads to 
anomalous transport along the backbone, such that this evolution is controlled 
by the Riemann-Liouville fractional integration with respect to time.
A rigorous mathematical procedure is developed to replace the 
low limit of fractional integration from a finite time 
$t_0=a\geq 0$ by setting it at $t = -\infty$. 
To preserve physical causality, we implement an adiabatic regularization technique by 
introducing an infinitesimally small real part (Landau damping like) into 
the Laplace/Fourier integration parameter. Crucially, in the quantum comb model, 
this approach uncovers non-trivial solutions that are fundamentally absent under 
conventional finite-time 
horizons in fractional time solutions. We demonstrate these history-based states 
within a comb geometry, which yields a periodic solution whose non-decaying behavior 
bears the structural signatures of a quantum time crystal.
\end{abstract}


\end{frontmatter}

\section{Introduction}\label{int}

In the study of fractional evolution in complex systems, one often encounters 
the initial-value problem for the fractional time derivative. An issue usually arises 
when the fractional operator is written in terms of the Riemann-Liouville fractional derivative \cite{SaKiMa93,Po99,SoKlBl2002,KiSrTr2006}, which requires 
the definition of specific initial conditions of fractional-order  \cite{mainardi,MeKl00}. 
Often, this requirement is considered nonphysical and leads to an essential complication of problems 
in the task \cite{SoKlBl2002}.
Note that the Caputo and Riemann-Liouville fractional derivatives are 
based on the fractional Riemann-Liouville integration of order $\alpha$.  Defining in the time 
interval $t'\in[t_0,t]$, it reads
\begin{equation}\label{int-1}
    I^{\alpha}_{[t_0,t]}f(t)\equiv \pRL^{-\alpha}_{[t_0,t]}f(t)=\frac{1}{\Gamma(\alpha)}
    \int_{t_0}^t(t-t')^{\alpha-1}f(t')dt',
     \quad \quad 0<\alpha\leq 1,
\end{equation}
where $f(t)$ can be both $f(t)\in L^1$ as in a diffusion process  and $f\in L^2$ as a 
wave function in quantum mechanics.
The action of this fractional integration on any periodic in time functions destroys this
periodicity \cite{Kaslik2012,Io2023}. Details of this discussion are presented in \ref{app-A}.
In the present study, we address this monotonic-periodic dichotomy
by developing a rigorous mathematical procedure to replace the 
low limit of integration \eqref{int-1} from a finite time $t_0=a\geq 0$ 
by setting it at $t = -\infty$. 
This framework accounts for the complete and unbroken history of past states without 
requiring non-physical fractional initial conditions or artificial smoothness constraints. 
However, it should be noted that the central bottleneck of this formulation 
lies in ensuring the correct implementation of this causality. We resolve this 
challenge by introducing an infinitesimal real part to the transform variable in 
the Laplace-Fourier domain, by analogy with Landau damping \cite{Lanlif10}, which is subsequently 
taken to zero in the final expression. Fundamentally, this method is analogous to 
the classic approach used in the theory of dielectric relaxation, where causality is 
preserved in the frequency domain through an identical adiabatic switching technique \cite{Lanlif8} 

Another point related to the present research is that, by extending the time 
horizon to negative infinity, 
we can uncover solutions that are fundamentally absent when the initial conditions
for fractional derivatives are restricted 
to a finite time. Here, we demonstrate the existence of such unconventional 
quantum solutions within a complex quantum system modeled by comb geometry; see, e.g., 
\cite{WeHa86,ArBa91,bAHa00,IoMeHo2018}. Specifically, we find that this system possesses periodic 
solutions \textemdash a type of behavior that has not been previously reported or 
expected for comb structures. 
We subsequently associate these periodic solutions with the concept of a quantum time crystal.
The latter has attracted much attention since the seminal introduction
\cite{Wilczek2012,ShWi2012}, which eventually has triggered avalanches of
results and discussions in the literature; see \cite{Sacha_2018}.
This also includes experimental perspectives on photonic time crystals 
\cite{S-Moti-1-2023,S-Moti-2-2024}.
The term ``time crystal'' was borrowed from the solid state physics of crystalline 
structures, since it appears due to spontaneous braking of continuous symmetry 
(translation invariance) \cite{strocchi05}. In the present research, 
we verify this idea for a quantum system with memory, which is described 
in the framework of fractional calculus \cite{SaKiMa93}. 
In the field of fractional dynamics, this phenomenon should result in 
the destruction of the (absolutely) monotonic behavior of the system without any 
additional periodicity in the system.

The paper is organized as follows. The comb model is introduced in Section \ref{sp}. 
In Section \ref{Fa}, we obtain a fractional generalization of the Schr\"odinger equation with the 
fractional derivative in the Marchaud sense. The existence of periodic solutions on 
quantum combs is demonstrated in Sections \ref{qc} and \ref{2d-comb}. 
Section \ref{summary} concludes the discussion.
Additional considerations of fractional analyses and Fourier transformation
are considered in Appendices A, B, and C.

\section{The comb model}\label{sp}

It is well known that the scaling variable for Brownian motion in a $d$-dimensional space 
$\mathbb{R}^d$ is $\kappa = |x|/t^{1/2}$ \cite{risken,BoGe90,MeKl00}. The corresponding probability 
density function (PDF) decays monotonically as 
$P(x,t) \sim t^{-d/2}\exp\left(-|x|^2 / Dt\right)$, 
where $D$ denotes the diffusion coefficient. For anomalous subdiffusion characterized 
by a power-law mean squared displacement (MSD) 
$\langle x^2(t)\rangle \sim t^{\alpha}$ ($0 < \alpha < 1$), 
the self-similar scaling variable generalizes to $\kappa_\alpha = |x|/t^{\alpha/2}$ 
\cite{BoGe90,MeKl00}. In this regime, the asymptotic spatial PDF typically 
exhibits a stretched Gaussian behavior of the form 
$P(x,t) \sim t^{-\alpha d/2}
\exp\left[-c\left(|x|^2/D_{\alpha}t^{\alpha}\right)^{1/(2-\alpha)}\right]$, where $c$ is a constant.

\begin{figure}[h!]
 \begin{center}
 \includegraphics[width=8cm]{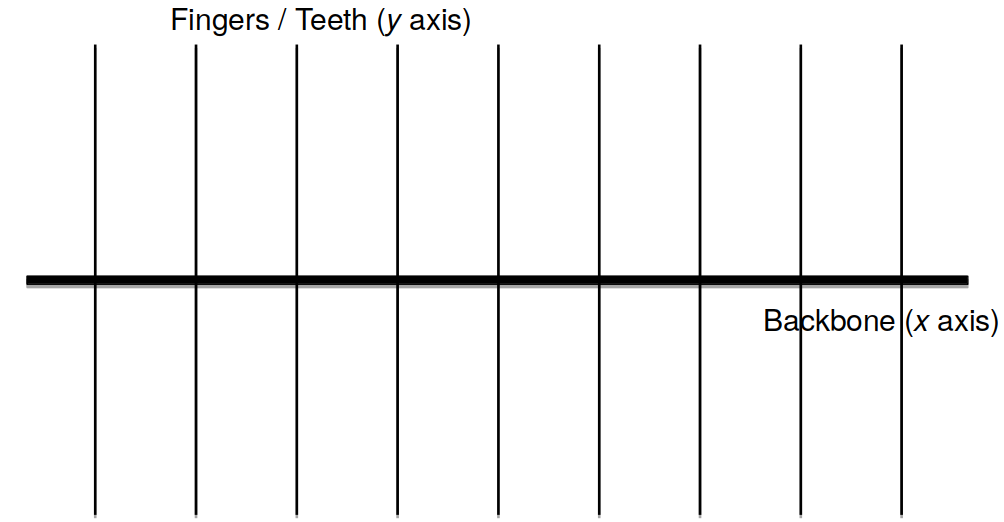}
 \end{center}
 \caption{The comb structure \cite{WeHa86,ArBa91}. The comb’s fingers, or teeth (y axis), are continuously and uniformly
distributed along the backbone (x axis) }\label{fig:comb}
\end{figure}

For $\alpha=1/2$, this subdiffusive scaling naturally emerges in topologically 
constrained environments, such as the comb model \cite{ArBa91,IoMeHo2019}. 
The governing phenomenological Fokker-Planck equation for the probability 
density function (PDF) $P(x,y,t)$ is given by \cite{ArBa91}
\begin{equation}\label{comb-eq-1}
    \partial_t P(x,y,t) = \delta(y) \partial_x^2 P(x,y,t) + D \partial_y^2 P(x,y,t).
\end{equation}
In this framework, the coordinate $x \in \mathbb{R}$ represents the backbone, while 
$y \in \mathbb{R}$ describes the side branches (fingers or teeth) continuously 
distributed along the backbone. All variables and parameters are expressed in dimensionless 
form; $D$ denotes the effective diffusion coefficient along the $y$ direction, 
whereas diffusion along the backbone ($x$ direction) occurs only at $y=0$,
as shown in Fig.~\ref{fig:comb}.
The system is subject to vanishing boundary conditions at infinity, namely 
$P(\pm\infty, y, t) = \partial_x P(\pm\infty, y, t) = 0$ 
and $P(x, \pm\infty, t) = \partial_y P(x, \pm\infty, t) = 0$. 
Various configurations for the initial condition at $t=0$ will be specified in the 
subsequent sections.

Following a standard procedure, we apply the Laplace transformation with respect to time, 
defined as $\clL\left[P(x,y,t)\right] = \tP(x,y,s)$, under the initial 
condition $P_0(x,y) = \delta(y)f_0(x)$. In the Laplace domain, we introduce the ansatz 
$\tP(x,y,s) = e^{-|y|\sqrt{s/D}}f(x,s)$, where $f(x,s) \equiv \tP(x,y=0,s)$ represents 
the backbone PDF. Substituting this ansatz into the Laplace-transformed governing 
equation and integrating with respect to $y$ over the entire domain yields the effective 
equation for the backbone PDF:
\begin{equation}\label{comb-eq-2}
    \sqrt{s} f(x,s) - \clA\partial_x^2f(x,s) = \clA f_0(x),
\end{equation}
where the effective parameter is defined as $\clA = \frac{1}{2\sqrt{D}}$. 
Next, applying the spatial Fourier transformation with respect to $x$, denoted 
by $\clF\left[f(x,s)\right] = \bar{f}(k,s)$, transforms Eq.~\eqref{comb-eq-2} 
into the Montroll-Weiss equation \cite{MoWe65}:
\begin{equation}\label{MoWe-eq-3}
    \bar{f}(k,s) = \frac{\clA\bar{f}_0(k)}{\sqrt{s} + \clA k^2}.
\end{equation}
Setting $\bar{f}_0(k)=1$, the inverse Fourier transform of Eq.~\eqref{MoWe-eq-3} yields
\begin{multline}\label{MoWe-eq-4}
    f(x,s) = \frac{1}{2\pi}\int_{-\infty}^{\infty} 
    \frac{e^{ikx} \, dk}{(k + i s^{1/4}\clA^{-1/2})(k - i s^{1/4}\clA^{-1/2})}  \\
    = \frac{\sqrt{\clA}}{2} s^{-1/4} e^{-|x| s^{1/4} \clA^{-1/2}}.
\end{multline}
The inverse Laplace transformation can then be evaluated using the definition of 
the Wright function \cite{MaMuPa2010}:
\begin{equation}\label{wright_fun-5}
    W_{\lambda,\mu}(z) = \frac{1}{2\pi i}\int_{\rm Ha} e^{\sigma + z\sigma^{-\lambda}} 
    \frac{d\sigma}{\sigma^{\mu}}, \quad \lambda > -1, \; \mu \in \mathbb{C},
\end{equation}
where $\rm Ha$ denotes the Hankel contour. Mapping Eq.~\eqref{MoWe-eq-4} 
to this definition with the substitutions $\sigma = st$, $\lambda = -1/4$, 
$\mu = 1/4$, and the similarity argument $z = -\clA^{-1/2}|x|t^{-1/4}$ yields 
the exact solution for the backbone PDF:
\begin{equation}\label{comb-sol-6}
    P(x,y=0,t) = f(x,t) = \frac{\sqrt{\clA}}{2} t^{-3/4} 
    W_{-\frac{1}{4},\frac{1}{4}}\left(-\clA^{-1/2}|x|t^{-1/4}\right),
\end{equation}
which naturally scales with the parameter $\kappa = |x|/t^{1/4}$ (or $x^2 t^{-1/2}$) 
that indicates subdiffusion.

Importantly, the backbone PDF alone does not conserve the probability, 
as the particles continuously escape into the side branches. Integrating 
Eq.~\eqref{MoWe-eq-4} over the spatial domain yields:
\begin{equation}
    \int_{-\infty}^{\infty} f(x,s) \, dx = \bar{f}(k=0,s) = \clA s^{-1/2},
\end{equation}
whose inverse Laplace transform characterizes the temporal decay of the backbone population:
\begin{equation}\label{norm-backbone}
    \int_{-\infty}^{\infty} f(x,t) \, dx = 
    \frac{\clA t^{-1/2}}{\Gamma(1/2)} = \frac{t^{-1/2}}{2\sqrt{D}\Gamma(1/2)}.
\end{equation}
To calculate the backbone MSD for the entire system, we must take into account the
marginal PDF, $\tilde{P}_1(x,s) = \int_{-\infty}^{\infty} \tP(x,y,s) 
dy = \clA^{-1} s^{-1/2}\bar{f}(k,s)$. This leads directly to the subdiffusive behavior:
\begin{multline}\label{msd-final}
    \langle x^2(t) \rangle = \clL^{-1} 
    \left[ -\left. \frac{d^2 \bar{P}_1(k,s)}{dk^2} \right|_{k=0} \right] 
    = 2\clA \clL^{-1}[s^{-3/2}]  \\
    = \frac{4\clA}{\Gamma(1/2)} t^{1/2} = \frac{2}{\sqrt{D}\Gamma(1/2)} t^{1/2}.
\end{multline}

\section{Fourier analysis and fractional Schr\"odinger equation}\label{Fa}

Let us return to Eq.~\eqref{comb-eq-2} and evaluate its inverse Laplace transformation by 
mapping the Hankel inversion contour to the imaginary axis ($s = i\xi$). 
This yields the following sequence of transformations:
\begin{align}\label{fa-1}
    \clL^{-1}\left[s^{1/2}f(x,s)\right] &\equiv \frac{1}{2\pi i} 
    \int_{-i\infty}^{i\infty} s^{1/2} f(x,s) e^{st} \, ds \nonumber \\
    &= \frac{1}{2\pi} \int_{-\infty}^{\infty} (i\xi)^{1/2} f(x,i\xi) e^{i\xi t} \, d\xi \nonumber \\
    &= \frac{1}{2\pi} \int_{-\infty}^{\infty} (i\xi)^{1/2} \tilde{\psi}(x,\xi) e^{i\xi t} \, d\xi
    \nonumber \\
    &= \frac{1}{2\pi} \int_{-\infty}^{\infty} (i\xi)^{1/2} e^{i\xi t} 
    \left\{ \int_{-\infty}^{\infty} \psi(x,t') e^{-i\xi t'} \, dt' \right\} d\xi \nonumber \\
    &= \int_{-\infty}^{\infty} \psi(x,t') \left\{ \frac{1}{2\pi} \frac{d}{dt} 
    \int_{-\infty}^{\infty} (i\xi)^{-1/2} e^{i\xi (t-t')} \, d\xi \right\} dt' \nonumber \\
    &= \frac{1}{\Gamma(1/2)} \frac{d}{dt} \int_{-\infty}^{t} (t-t')^{-1/2} \psi(x,t') \, dt' 
    \nonumber \\
    &= \frac{1}{\Gamma(1/2)} \int_{-\infty}^{t} (t-t')^{-1/2} \partial_{t'} \psi(x,t') \, dt'.
\end{align}
To evaluate the inner integral over $\xi$ in Eq. \eqref{fa-1}, we introduce a 
regularization parameter $\varepsilon > 0$, and utilize the standard integral 
representation \cite{BaEr54}:
\begin{equation}\label{bateman-ref}
    \lim_{\varepsilon \to 0^+} \int_{-\infty}^{\infty} (\varepsilon +i\xi)^{-\nu} e^{i\xi\tau} 
    \, d\xi 
    = 
    \begin{cases}
        \frac{2\pi \tau^{\nu-1}}{\Gamma(\nu)}, & \tau > 0, \\
        0, & \tau < 0,
    \end{cases}
\end{equation}
which holds for $\Re(\nu) > 0$. 

From a basic physics perspective, the introduction of a 
small regularization parameter $\varepsilon$ such that $\Re(\varepsilon) > 0$ is 
needed to guaranty causality. The procedure is similar to the adiabatic 
switching procedure customarily applied in dielectric relaxation and other 
linear-response problems alike \cite{Lanlif10,Lanlif8}. For $\nu = 1/2$, 
the resulting Heaviside step function $\Theta(t - t')$ naturally enforces the causal 
constraint $z = t - t' > 0$, restricting the upper integration limit of $t'$ to $t$, see 
\ref{app-B}.

The final two expressions in Eq.~\eqref{fa-1} reflect a well known 
equivalence between the Riemann-Liouville and Caputo fractional derivatives:
\begin{equation}
\pRL_t^{\half}\psi(x,t)=\pDC_t^{\half}\psi(x,t)\equiv \clD_t^{\half}\psi(x,t)
\end{equation}
which strictly holds when the lower limit of integration is extended to $-\infty$.

It should be pointed out that extending the lower limit of the fractional derivative 
from zero to negative infinity requires a transition from the classical probability 
density $f(x,t)$ defined for $t \in \mathbb{R}_+ \equiv [0,\infty)$ to a generalized 
field variable $\psi(x,t)$ defined over the entire real line $t \in \mathbb{R}$. 
This extension is mathematically accomplished by absorbing the imaginary unit $i$ 
into the definition of the function through mapping $f(x,t) \rightarrow \psi(x,t)$. 
Under this transformation, $\psi(x,t)$ can lose its interpretation as a positive-definite 
probability density function and can, in general, become complex-valued with an additional 
condition of absolute integrability $\int_{-\infty}^{\infty}|\psi(x,t)|dt < \infty$,
which ensures the Fourier transformation performed in Eq. \eqref{fa-1}
(note that $f(x,t)\in L^1$ is the PDF). If, however, $\psi(x,t)\in L^2$, then the Plancherel 
theorem \cite{ReSi75} ensures the existence of the Fourier transform of $\psi(x,t)$
for $t\in R(-\infty,\infty)$.

Ultimately, replacing the Laplace inversion with the inverse Fourier transformation 
maps the governing subdiffusive transport into a fractional inhomogeneous 
equation of the form:
\begin{equation}\label{fa-2}
    \clD_t^{\half}\psi(x,t) = \clA\partial_x^2\psi(x,t) + \delta(t)f_0(x).
\end{equation}
Equation \eqref{fa-2} dualizes the Cauchy problem introduced in Sec.~\ref{sp}, which 
is conventionally governed by the Laplace inversion of Eq.~\eqref{comb-eq-2} on 
the positive half-line:
\begin{equation}\label{fa-3}
    \pRL_{[0,t]}^{\half}f(x,t) = \clA\partial_x^2f(x,t) + \delta(t)f_0(x),
\end{equation}
where $\pRL_{[0,t]}^{1/2}$ denotes the standard Riemann-Liouville fractional 
derivative of order $1/2$ defined over the causal interval $t \in [0, \infty)$.

Although Eq.~\eqref{fa-2} preserves the structural properties of the Cauchy 
problem described by Eq.~\eqref{fa-3}, the two equations are fundamentally distinct.
Equation \eqref{fa-3} describes the backbone subdiffusion and its treatment is considered
in Sec. \ref{sp} with the solution in the form of the Wright function \eqref{comb-sol-6},
where non-trivial dynamics are strictly dictated by the source term $\delta(t)f_0(x)$  
through  the dispersion relation $\clA k^2 + \sqrt{s} = 0$ in the Fourier-Laplace domain.

\subsection{Time fractional Schr\"odinger equation with Marchaud derivative}

In complete contrast to Eq.~\eqref{fa-3}, the Riemann-Liouville fractional 
derivative with a lower limit at negative infinity in Eq. \eqref{fa-2} 
can be equivalently expressed in the form of the Marchaud fractional derivative 
\cite{SaKiMa93,ferrari}. For $0 < \nu < 1$, this relationship is demonstrated 
by the following chain of transformations:
\begin{align}\label{fa-5}
    \clD_t^{\nu}f(t) &= \frac{1}{\Gamma(1-\nu)}\int_{-\infty}^t 
    \frac{f'(\tau) \, d\tau}{(t-\tau)^{\nu}} = 
    \frac{1}{\Gamma(1-\nu)}\int_{0}^{\infty} \frac{f'(t-\tau) \, d\tau}{\tau^{\nu}} \nonumber \\
    &= \frac{\nu}{\Gamma(1-\nu)}\int_{0}^{\infty} \frac{f(t)-f(t-\tau)}{\tau^{1+\nu}} \, d\tau 
    \equiv \mbfD_t^{\nu}f(t),
\end{align}
where the prime denotes the first derivative with respect to time, and $\mbfD_t^{\nu}$ 
represents the Marchaud operator. Under this definition, the exponential function 
$T(t) = e^{-\omega t}$ (with $\omega > 0$) serves as an eigenfunction of the equation 
\begin{equation}\label{fa-5a}
    i\mbfD^{\nu}_t T(t) = \clE T(t),
\end{equation}
satisfying the branch relation $\sqrt{-\omega} = -i \clE$ 
for the eigenvalue $\clE = -\sqrt{\omega}$ when $\nu = 1/2$, \cite{SaKiMa93,ferrari}.
It should be pointed out that this is the first main result that makes it possible to 
formulate fractional quantum mechanics in terms of the Marchaud 
fractional derivative. The latter enables periodic solution in non-Markovian 
quantum dynamics in terms of time crystals.

Consequently, for $t>0$, the exact Green function for the time-fractional 
Schr\"odinger equation,
\begin{equation}\label{fa-6}
    i\mbfD_t^{\half}\psi(x,t) = \hat{H}\psi(x,t), \quad \hat{H} = \clA \hat{k}^2, 
    \quad \hat{k} = -i\partial_x,
\end{equation}
can be derived. Since the temporal evolution scales with $\omega = e^2$, 
the corresponding propagator is governed by the squared Hamiltonian operator 
$\exp(-\hat{H}^2 t)$. In the coordinate representation, the Green function reads:
\begin{multline}\label{fa-7}
    G(x,x';t) \equiv G(x-x',t) = \langle x | e^{-\hat{H}^2 t} | x' \rangle  \\
    = \frac{1}{2\pi}\int_{-\infty}^{\infty} \exp\left[-\clA^2 t k^4 + ik(x-x')\right] dk,
\end{multline}
subject to the initial condition $G(x,x';t=0) = \delta(x-x')$. 
This propagator completely determines the evolution of the wave function via the convolution:
\begin{equation}
    \psi(x,t) = \int_{-\infty}^{\infty} G(x-x',t) f_0(x') \, dx',
\end{equation}
where $\psi(x,t=0) = f_0(x)$ is the initial profile. Here, the state $|x\rangle$ 
represents the position eigenbasis, whose transformation to the momentum representation 
follows the standard convention $\langle k|x\rangle = \frac{1}{\sqrt{2\pi}}e^{-ikx}$ 
(or equivalently, $\langle x|k\rangle = \frac{1}{\sqrt{2\pi}}e^{ikx}$).

To evaluate the Fourier integral \eqref{fa-7}, we first apply the complex coordinate transformation 
$\eta = ik$, which maps the integration path to a Bromwich-like contour. 
This allows us to recast the spatial propagator as a formal inverse Laplace 
transformation with respect to $\xi$:
\begin{equation}
    G(x-x',t) = \clL_\eta^{-1}\left[\exp(-\clA^2 t \eta^4)\right](x-x').
\end{equation}
Next, we take the spatial Mellin transformation with respect to the coordinate variable 
$z = x-x'$. Using the dual relation between the Laplace and Mellin 
transforms \cite{Ob74}, we can write:
\begin{align}\label{fa-8}
    \breve{G}(p,t) &\equiv \clM\left[G(x-x',t)\right](p) \nonumber \\
    &= \frac{1}{\Gamma(1-p)} \clM\left[\clL\left[G(x-x',t)\right](\eta)\right](1-p) \nonumber \\
    &= \frac{1}{\Gamma(1-p)} \clM\left[\exp(-\clA^2 t \eta^4)\right](1-p) \nonumber \\
    &= \frac{\Gamma[(1-p)/4]}{4\Gamma(1-p)} \left(\clA^2 t\right)^{-(1-p)/4}.
\end{align}
The real-space Green function is subsequently recovered by the inverse Mellin transformation, 
$\int_{C} \breve{G}(p,t) (x-x')^{-p} \, dp / (2\pi i)$. Expressing this inversion as a 
Mellin-Barnes contour integral allows us to identify the solution in terms of 
the Fox $H$-function \cite{MaSaHa10}:
\begin{align}\label{fa-9}
    G(x-x',t) &= \frac{1}{2\pi i} \int_{C} \frac{\Gamma[(1-p)/4]}{4\Gamma(1-p)} 
    \left(\clA^2 t\right)^{-(1-p)/4} (x-x')^{-p} \, dp \nonumber \\
    &= \frac{1}{4}\left(\clA^2 t\right)^{-1/4} H_{1,1}^{0,1}
    \left[\frac{x-x'}{(\clA^2 t)^{1/4}} \left| 
    \begin{array}{c} (\frac{3}{4},\frac{1}{4}) \\ (0,1) \end{array} \right.\right] \nonumber \\
    &= \left(\clA^2 t\right)^{-1/4} H_{1,1}^{0,1}\left[\frac{(x-x')^4}{\clA^2 t} 
    \left| \begin{array}{c} (\frac{3}{4},1) \\ (0,4) \end{array} \right.\right].
\end{align}
As clearly revealed by the structural argument of the Fox $H$-function, the 
underlying process obeys the invariant scaling parameter 
$\kappa = (x-x')^4 / (\clA^2 t)$, which can be expressed in terms of the baseline 
subdiffusive scaling as $[x^2/t^{1/2}]^2$.

\section{Quantum comb}\label{qc}

Non-Markov quantum dynamics on a quantum comb has been extensively studied, and a 
comprehensive overview of recent advances is available in the literature; 
see, for example, Ref.~\cite{Io2024}. The time-dependent Schr\"odinger equation for 
the Green function $G(x,y,t)$ of the quantum comb is given by~\cite{Io2009}
\begin{equation}\label{qc-1}
    i\hbar\partial_t G(x,y,t) = \delta(y)\hat{H}(x) G(x,y,t) - 
    \frac{\hbar^2}{2m}\partial_y^2 G(x,y,t),
\end{equation}
subject to the localized initial condition $G(x,y,t=0) = \delta(x)\delta(y)$. 
The corresponding wave function evolves according to the convolution 
$\psi(x,y,t) = \iint G(x,x',y,y';t)\psi_0(x',y') \, dx' dy'$. 
For convenience, all variables and parameters, including the Planck constant 
$\hbar$ and the particle mass $m$ are expressed in dimensionless form. 
We emphasize that the Hamiltonian operator on the right-hand side of 
Eq.~\eqref{qc-1} is strictly Hermitian.

Away from the backbone ($y \neq 0$), the system reduces to a free quantum 
particle whose propagation is governed by the standard Feynman propagator~\cite{feynman}
\begin{equation}\label{feynman-K}
    K(y,t;y_0,t_0) = \left[\frac{2\pi i \hbar(t-t_0)}{m}\right]^{-1/2} 
    \exp\left[\frac{im(y-y_0)^2}{2\hbar(t-t_0)}\right].
\end{equation}
Restricting our focus to the case where particles originate from the backbone 
($y_0 = 0$ at $t_0 = 0$), the full Green's function $G(x,y,t)$ can be resolved 
in the Laplace domain. 
Applying the temporal Laplace transformation, the structural ansatz 
is expressed as:\footnote{The Laplace transformation of the propagator \eqref{feynman-K}
with respect to time can be performed, that is, 
$\clL[(\pi t)^{-1/2}e^{-a(y)/4t}]=s^{-1/2}e^{-\sqrt{a(y) s}}$, since $\Re\, (a(y))\geq 0$. 
The ansatz \eqref{qc-2} explicitly includes only the exponential part of the Laplace transform,
while the power law part $s^{-1/2}$, which is the Laplace transform at $y=0$ also 
belongs to the backbone and is contained in the backbone Green function $\tlG(x,s)$.}
\begin{equation}\label{qc-2}
    G(x,y,t) = \clL^{-1}\left[\tilde{G}(x,y,s)\right] = \clL^{-1}
    \left[ e^{-|y|\sqrt{-2ism/\hbar}} \tlG(x,s)\right].    
\end{equation}
Substituting this ansatz into the Laplace-transformed governing equation and 
evaluating the discontinuity across $y=0$ yields the effective 
equation for the backbone Green's function, $\clG(x,s) \equiv \tilde{G}(x,y=0,s)$ \cite{Io2024}:
\begin{equation}\label{qc-3}
   - \sqrt{-2i\left(\frac{\hbar^3}{m}\right)s} \, \tlG(x,s) - \hat{H}(x)\tlG(x,s) = i\hbar\delta(x).
\end{equation}

\subsection{Quantum relaxation}\label{qr}

\begin{figure}[h!]
 \begin{center}
 \includegraphics[width=10cm]{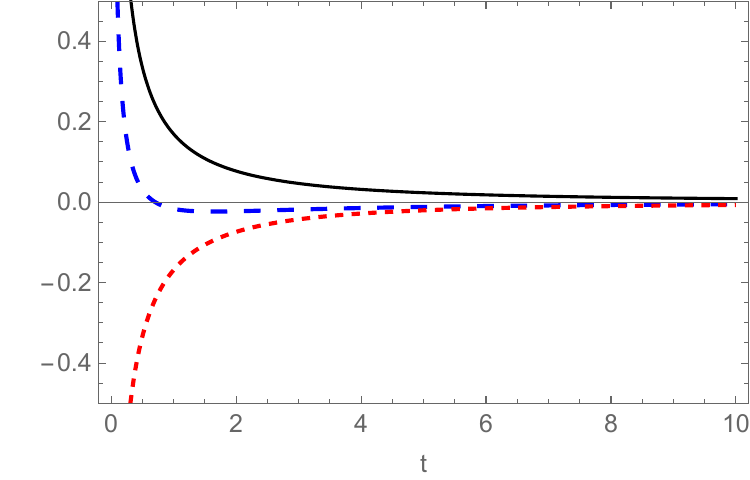}
 \end{center}
 \caption{(Color online) Power law relaxation according to Eq. \eqref{qr-2}; real part 
 (blue dashed line), 
 imaginary part (red doted line), absolute value (black solid line). 
 We set $\clB=\hbar={H}=1$}\label{fig:ML}
\end{figure}

First, we consider the case of standard fractional quantum relaxation in 
the comb structure \cite{IoMeHo2019,Io2024,Io2011}. The inverse Laplace transformation 
of the backbone Green function, satisfying the structural form of Eq.~\eqref{qc-3}, 
can be expressed as the Bromwich integral
\begin{equation}\label{qr-1}
 \clG(x,t) = \frac{1}{2\pi i}\int_{-i\infty}^{i\infty} \frac{-i\hbar e^{st}}{(-i\clB s)^{1/2}
 + \hat{H}(x)} \, ds \, \delta(x),
\end{equation}
where the quantum parameter is defined as $\clB = 2\hbar^3/m$. Evaluating 
this inversion leads directly to the explicit time-dependent representation for 
the backbone Green function:
\begin{align}\label{qr-2}
 \clG(x,t) &\equiv \clL^{-1}\left[\tilde{\clG}(x,s)\right](t) \nonumber \\
 &= -i\hbar(-i\clB t)^{-1/2} E_{\half,\half}\left(-\sqrt{it}\hat{\clH}\right) \delta(x) \nonumber \\
 &= \hbar(i\clB t)^{-1/2} E_{\half,\half}\left(-\sqrt{it}\hat{\clH}\right) \delta(x),
\end{align}
where $E_{\alpha,\beta}(z)$ denotes the two-parameter Mittag-Leffler function \cite{BaEr53}, 
and the rescaled Hamiltonian operator is defined via $\hat{\clH} = \hat{H}\sqrt{m / 2\hbar^3}$ 
such that $\hat{\clH}^2 = m\hat{H}^2 / 2\hbar^3$.
The schematic behavior of the monotonic power law relaxation is shown in 
Fig. \ref{fig:ML} for $0<t<3$.

\subsection{Quantum time crystal}\label{qtc}

Evaluating the inverse Laplace transformation in Eq.~\eqref{fa-1} yields the relation:
\begin{equation}\label{Lapl-Four}
    \clL^{-1}\left[ s^{1/2} f(s) \right] = \clD_t^{\half}f(t).
\end{equation}
Applying this mapping to Eq.~\eqref{qc-3} produces the quantum counterpart for the 
backbone Green function:
\begin{equation}\label{qtc-a1}
    (-i\clB)^{1/2}\clD^{\half}_t\clG(x,t) + \hat{H}(x)\clG(x,t) = -i\hbar\delta(x)\delta(t).
\end{equation}
A compelling question emerges within this non-Markovian quantum framework: 
does Eq.~\eqref{qtc-a1} admit periodic in time solutions? 

To explore this, the Riemann-Liouville fractional derivative can be replaced by the 
Marchaud operator $\mbfD^{\half}_t$, given their equivalence, as demonstrated in Eq.~\eqref{fa-5}. 
The time-fractional Schr\"odinger equation then reads:
\begin{equation}\label{qtc-a2}
    (-i\clB)^{1/2}\mbfD^{\half}_t\clG(x,t) + \hat{H}(x)\clG(x,t) =-i \hbar\delta(x)\delta(t).
\end{equation}

We seek a periodic solution to Eq. \eqref{qtc-a2} using the Marchaud eigenvalue identity 
$$\mbfD^{\half}_t e^{i\lambda\omega t} = (i\lambda\omega)^{1/2}e^{i\lambda\omega t},$$
where $\omega = \frac{2\pi}{T}$ represents the fundamental frequency and $T$ 
is a period. Expanding the Green's function as a formal Fourier series yields:
\begin{equation}\label{qtc-1}
    \clG(x,t) = \sum_{k=-\infty}^{\infty} c_k(x)e^{ik^l\omega t},
\end{equation}
where $\lambda\equiv\lambda(k)=k^l$ with $(l,|k|)\in \mathbb{Z}_+$, such that $k^l\in \mathbb{Z}.$
Substituting Eq.~\eqref{qtc-1} into Eq.~\eqref{qtc-a2},
and Fourier transforming a periodic function with period $T$
isolates the governing equation for each harmonic component $k$:
\begin{equation}\label{qtc-2}
    \left[ (\clB)^{1/2}(\omega k^{l})^{1/2} + \hat{H}(x) \right] c_k(x) =-i \hbar\omega\delta(x)/2\pi,
    \quad\quad  0\leq t \leq T.
\end{equation}
Solving for the coefficients $c_k(x)$ and reconstructing the full Fourier series, 
while noting that $\frac{1}{T} = \frac{\omega}{2\pi}$, determines the periodic 
backbone Green's function explicitly:
\begin{equation}\label{qtc-3}
    \clG(x,t) =  \frac{-i\hbar }{T}\sum_{k=-\infty}^{\infty} 
    \frac{e^{ik^l\omega t}}{(\clB)^{1/2}(\omega k^l)^{1/2} + \hat{H}(x)}\delta(x),
\end{equation}
This solution can be immediately extended periodically on the entire time axis $0\leq t<\infty$,
due to the periodicity of $\clG(x,t)$ over time.\footnote{This also implies  
$c_k=\int_0^T\clG(x,t)e^{-i{k}^l\omega t}dt=\int_{nT}^{(n+1)T}\clG(x,t)e^{-i{k}^l\omega t}dt$,
since $\int_0^T\exp[i[k^l-{k'}^l\omega t]dt=T\delta_{k,k'}$}

It should be noted that in the definition of the Green's function in Eq.~\eqref{qtc-3}, 
the variable $x$ explicitly designates the coordinate on the backbone. 
Therefore, to define the backbone wave function $\psi(x,t)$, 
the spatial convolution with the initial state $\psi_0(x)$ is applied 
through $\psi(x,t) = \int_{-\infty}^{\infty} \clG(x-x',t)\psi_0(x') \, dx'$. 
Evaluating this convolution transforms Eq.~\eqref{qtc-3} into the following explicit 
modal expansion
\begin{equation}\label{qtc-4}
    \psi(x,t) = \frac{-i\hbar}{T\sqrt{\clB}} \sum_{k=-\infty}^{\infty} 
    \frac{e^{ik^l\omega t}}{\sqrt{k^l\omega} + \hat{\clH}(x)} \psi_0(x),
\end{equation}
where the rescaled Hamiltonian operator is defined as $\hat{\clH}(x) = \hat{H}(x)\sqrt{m/2\hbar^3}$.

For a practical implementation or numerical evaluation of Eq.~\eqref{qtc-4}, it is 
convenient to project the system onto the eigenfunctions of the rescaled Hamiltonian, 
satisfying the eigenvalue problem $\hat{\clH}(x)\phi_\clE(x) = \clE\phi_\clE(x)$. 
Here, the eigenvalues $\clE$ can belong to a discrete spectrum (associated with bound 
states $e_n$) or a continuous spectrum. Expanding an arbitrary initial condition as a 
superposition of these eigenstates, $\psi_0(x) = \sum_\clE c_\clE \phi_\clE(x)$, allows us to 
track each mode independently. For a fixed eigenstate $e$ corresponding to the 
specialized initial condition $\psi_0(x) = \phi_\clE(x)$, the temporal evolution of the 
wave function is completely determined by a modal evolution operator $\hat{U}_e(t)$, 
which reads 
\begin{equation}\label{qtc-5}
    \psi(x,t) = \hat{U}_\clE(t)\phi_\clE(x) = \frac{-i\hbar }{T\sqrt{\clB}} 
    \sum_{k=-\infty}^{\infty} \frac{e^{ik^l\omega t}}{\sqrt{k^l\omega} + \clE} \phi_\clE(x).
\end{equation}

\subsection{Periodic solution for l=1}\label{reg-a}

\begin{figure}[h!]
 \begin{center}
 \includegraphics[width=10cm]{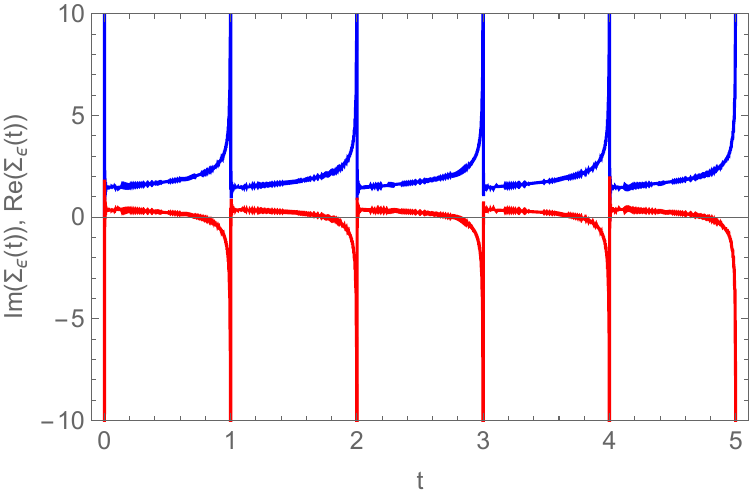}
 \end{center}
 \caption{(Color online) $\Sigma_\clE(t)$ vs $t$ for $N=1000$, $\clE=0.5$, $\omega=2\pi$; real part (blue line), imaginary part (red line)}\label{fig:Sigma}
\end{figure}

Consider the summation defining the temporal evolution in Eq.~\eqref{qtc-5} for the linear dispersion
with $N(k)=k$. Then we have
\begin{align}\label{reg-1}
    \Sigma_\clE(t) = \sum_{k=-\infty}^{\infty} \frac{e^{ik\omega t}}{\sqrt{k\omega} + \clE} 
    =\frac{1}{\clE}
    +\frac{1}{\sqrt{\omega}}\sum_{k=1}^{\infty}\left(\frac{e^{ik\omega t}}
    {\sqrt{k}+\clE/\sqrt{\omega}}+     
    \frac{e^{-ik\omega t}}{i\sqrt{k}+\clE/\sqrt{\omega}}\right).
\end{align}
This series possesses singular terms at the periodic driving points $t = nT$ 
(where $\omega t = 2\pi n$), leading to localized divergences, while it converges 
 at all other (non-integer) times. As demonstrated in 
Sec.~\ref{qr}, passing to the continuous limit regularizes these singularities, 
mapping the distribution onto the well-behaved Mittag-Leffler function. 
Therefore, to handle 
this divergence numerically, a regularization procedure must be implemented, such as 
truncating the summation profile to a finite number of modes $|k| \leq N < \infty$. 
A typical numerical evaluation of $\Sigma_\clE(t)$ under this truncation is illustrated in 
Fig.~\ref{fig:Sigma} for $N = 1000$, where the sharp truncation does not cause the 
wave function to deviate from the strict periodicity.


We should bear in mind that these singular spikes are natural as well as the initial condition 
at $t=0$ is. This follows from the singular behavior of the finger's Green function 
\eqref{feynman-K} on the backbone at $y=y_0=0$. This initial time singularity also exists 
in the continuous relaxation solution \eqref{qr-2}.
Due to periodicity, this initial singular behavior becomes recurrent at every $t=nT$. 
Therefore, a regularization procedure 
is nothing more than a reformulation of the initial condition, 
which can also include the truncation  of the sum in Eq. \eqref{reg-1}.
The analytical properties of infinite spikes are discussed in \ref{app-C}


In the case where $|\clE/\sqrt{\omega}|<1$, evolution of \(\Sigma_\clE(t)\) in Eq. \eqref{reg-1} 
can be approximated by  the Lerch transcendent \cite{BaEr54} as follows
\begin{equation}
    \Phi(z,s,a)=\sum_{k=0}^{\infty} \frac{z^k}{(k+a)^s},\qquad |z|<1,
\end{equation}
with analytic continuation to $z=e^{i\omega t}$ for $t\notin\mathbb Z$. Then
 \begin{equation} 
 F(t)=\frac{1}{\sqrt{\omega}}\left[ 
 \Phi\left(e^{i\omega t},\frac12,\frac{\clE^2}{\omega}\right) -
 i\Phi\left(e^{-i\omega t},\frac12,\frac{\clE^2}{\omega}\right) \right] -\frac{1}{\clE}\\. 
 \end{equation}
This is a useful closed-form representation for non-integer $t$ since it has the same discontinuity 
property of summation in \eqref{reg-1}. That is, $F(t)$ is a good approximation of $\Sigma_e(t)$,
which is also supported by numerical verifications.


\subsection{Periodic solution for l=3}\label{reg-b}

\begin{figure}[h!]
 \begin{center}
 \includegraphics[width=10cm]{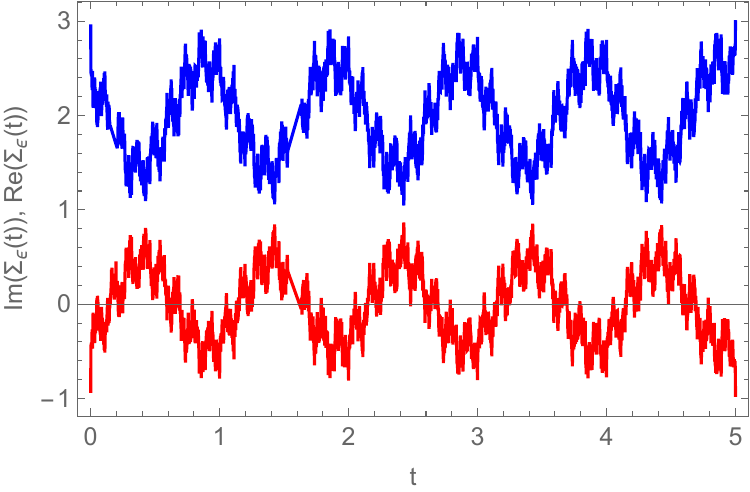}
 \end{center}
 \caption{(Color online) $\Sigma_\clE(t)$ vs $t$ due to Eq. \eqref{regb-1} for the same parameters as in Fig.~\ref{fig:Sigma}; real part (blue color), imaginary part (red color).}\label{fig:G_t}
\end{figure}

Consider the summation defining the temporal evolution in Eq.~\eqref{qtc-5} for the cubic dispersion
with $\lambda(k)=k^3$. Then we have
\begin{align}\label{regb-1}
    \Sigma_\clE(t) = \sum_{k=-\infty}^{\infty} \frac{e^{ik^3\omega t}}{\sqrt{k^3\omega} + \clE} 
    =\frac{1}{\clE}
    +\frac{1}{\sqrt{\omega}}\sum_{k=1}^{\infty}\left(\frac{e^{ik^3\omega t}}
    {\sqrt{k^3}+\clE/\sqrt{\omega}}+     
    \frac{e^{-ik^3\omega t}}{i\sqrt{k^3}+\clE/\sqrt{\omega}}\right).
\end{align}
This series \ref{regb-1} converges absolutely, since $$\sum_{k=-\infty}^{\infty} 
\left|\frac{e^{ik^3\omega t}}{\sqrt{k^3\omega} + \clE} \right|\sim \sum_k k^{-3/2}.$$
A typical numerical evaluation of $\Sigma_e(t)$ under this truncation is illustrated in 
Fig.~\ref{fig:G_t} for $N = 1000$, where the sharp truncation does not cause the 
wave function to deviate from periodicity, since contribution the rest of the series is negligibly
small.


Equation \eqref{regb-1} and its numerical plot in Fig.~\ref{fig:G_t} is a 
straightforward representation of the time crystal, which is the  second main result 
of the paper. It should be admitted that $l=3$ is the minimal dispersion power which 
ensures absolute convergence of the series \eqref{regb-1} and the stable time crystal structure. 


\subsection{Unitary quantum dynamics}\label{uqd}

By substituting the Caputo-Riemann-Liouville derivative with the 
Marchaud operator according to Eq.~\eqref{fa-5}, we can analyze the fractional 
quantum dynamics for $t>0$. This process is governed by the homogeneous counterpart 
of Eq.~\eqref{qtc-a1} under the spatial initial condition $\clG(x,t=0)=\delta(x)$:
\begin{equation}\label{uqd-1}
    \left(-i\frac{\hbar^3}{2m}\right)^{1/2}\mbfD^{1/2}_t\clG(x,t) + \hat{H}(x)\clG(x,t) = 0.
\end{equation}
Using the Marchaud eigenvalue relation, this time-fractional Schr\"odinger 
equation can be associated with a unitary quantum evolution operator for the non-Markovian process:
\begin{equation}\label{uqd-2}
    \hat{U}(t) \equiv \hat{\clG}(\hat{H}) = \exp\left[i\hat{\clH}_1^2 t\right],
\end{equation}
where the rescaled Hamiltonian satisfies $\hat{\clH}_1^2 = m\hat{H}_1^2/2\hbar^3$ with 
$\hat{H}_1=-\hat{H}$. 
Accordingly, the wave function evolves via the standard unitary prescription:
\begin{equation}\label{uqd-3}
   \psi(x,t) = \hat{U}(t)\psi_0(x).
\end{equation}
To some extent, the price paid for enforcing a strictly unitary time evolution in 
this framework is high. That is, the dispersion relation links the frequency 
with the squared Hamiltonian, resulting in effective quantum dynamics that mimic 
a nonlinear type of wave propagation (such as a quartic dispersion $\sim k^4$), 
which cannot be solved analytically for most forms of the potential energy in $\hat{H}$. 
For example, the dynamics of two interacting harmonic oscillators leads to quantum chaos in 
Eq. \eqref{uqd-3}. It should also be noted that this unitary solution results from the 
homogeneous part of Eq. \eqref{qtc-a2}, which, however, is the equation for the Green function.


\section{Time crystal solution of the 2D comb}\label{2d-comb}

The Green function of the 2D comb is described by the ansatz  \eqref{qc-2}
\begin{multline}\label{2dc-1}
    G(x,y,t)\rightarrow G(\clE,y,t) = \clL^{-1}\left[\tilde{G}(\clE,y,s)\right]  \\
    = \frac{1}{2\pi i}
    \int_{-i\infty}^{i\infty}     e^{-|y|\sqrt{-2ism/\hbar}} \tlG(\clE,s)ds. 
\end{multline}
Here, 
$$\tlG(\clE,s)\equiv\tlG(s)= \frac{-i\hbar}{\sqrt{2\pi T\clB}}
\sum_{k=-\infty}^{\infty} \frac{(s-ik^l\omega)^{-1}}{\sqrt{k^l}+ \clE/\sqrt{\omega}}$$ 
is the Laplace transform of the evolution operator in Eq. \eqref{qtc-5} with the 
summation \eqref{reg-1}, which yields
\begin{equation}\label{2dc-2}
    \tilde{G}(\clE,y,s)= \sum_{k=-\infty}^{\infty} C_k\frac{e^{-a\sqrt{-is}}}{s-ik^l\omega}
    =\sum_{k=-\infty}^{\infty} C_kR_k(s),
\end{equation}
where $C_k= \frac{-i\hbar}{\sqrt{2\pi T\clB}}\left(\sqrt{k^l}+\frac{ie}{\sqrt{\omega}}\right)^{-1}$
and $a\equiv a(y)=|y|\sqrt{2m/\hbar}>0$.
Then the inverse Laplace transform of $R_k(s)=(s-\beta)^{-1}e^{-\alpha^{1/2}s^{1/2}}$ in Eq. \eqref{2dc-1}, where $\beta=-ik^l\omega,\alpha=-ia^2$ reduces to the standard table
integration \cite{BaEr54}, which is 
\begin{multline}\label{2dc-3}
    R_k(t)=\clL^{-1}\left[R_k(s)\right](t)=\frac{e^{-\beta t}}{2}  \\
   \times \left[e^{-i\alpha^{1/2}\beta^{1/2}}
   {\rm Erfc}\left(\half\alpha^{1/2}t^{-1/2}-i\beta^{1/2}t^{1/2}\right) \right. \\
   + \left.
   e^{i\alpha^{1/2}\beta^{1/2}}
   {\rm Erfc}\left(\half\alpha^{1/2}t^{-1/2}+i\beta^{1/2}t^{1/2}\right)    \right]
\end{multline}
with the only condition $\Re\alpha>0$ \cite{BaEr54} and ${\rm Erfc(z)}$ being the 
complementary error function \cite{AbSt72,JaEmLo60}.
Note that the same result exists if $R_k(t)$ is presented in the form of a convolution integral:
$R_k(t)=\int_0^tp_{LS}(\tau)e^{ik\omega(t-\tau)}d\tau$, 
where $p_{LS}(\tau)\equiv p_{LS}(y,\tau) $ is the complex L\'evy-Smirnov (LS) density
\cite{Io2024,Ma2007,UcSi13}, defined by the inverse Laplace transformation 
\begin{equation}\label{2dc-4}
    p_{LS}(y,\tau)=\clL^{-1}\left[\tilde{p}_{LS}(s)\right]\equiv
    \clL^{-1}\left[e^{-a\sqrt{-is}}\right] 
        =
    \frac{\sqrt{-i}a}{2\sqrt{\pi}\tau^{3/2}}
    \exp\left[\frac{ia^2}{4\tau}\right]
\end{equation}
while $e^{ik^l\omega t}=\clL^{-1}\left[(s-ik^l\omega)^{-1}\right](t)$.

\begin{figure}[h!]
 \begin{center}
 \includegraphics[width=10cm]{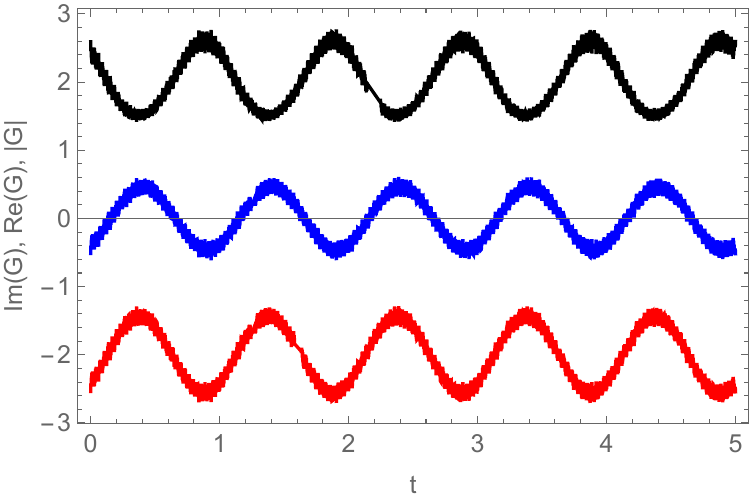}
 \end{center}
 \caption{ (Color online)Time crystal solution of the comb Green function at $y=0$ 
 according to Eq. \ref{2dc-5} with the dispersion power $l=5$ and  $\clE=0.5$, $N=50$, 
 $\omega=2\pi$, and $\clB=\hbar=T=1$. }\label{fig:G_e}
\end{figure}

Taking into account Eqs. \eqref{2dc-1}, \eqref{2dc-2}, and \eqref{2dc-3}, we obtain 
the comb Green function in the form of the following summation 
\begin{equation}\label{2dc-5}
    G(\clE,y,t) = \frac{-i\hbar}{\sqrt{2\pi T\clB}} \sum_{k=-\infty}^{\infty}
    \left(\sqrt{k^l}+\frac{\clE}{\sqrt{\omega}}\right)^{-1}R_k(t).
\end{equation}
On the backbone, when $\alpha=0$ and ${\rm Erfc}(z)+{\rm Erfc}(-z)=2$, we obtain
\begin{equation}\label{2dc-6}
    G(\clE,0,t) = \frac{-i\hbar}{\sqrt{2\pi T\clB}} \sum_{k=-\infty}^{\infty}
    \left(\sqrt{k^l}+\frac{\clE}{\sqrt{\omega}}\right)^{-1}\exp[ik^l\omega t]
\end{equation}
 Its picture presentation for $l=5$ is shown in Fig.~\ref{fig:G_e} 
 

For the analytical treatment of Eq. \eqref{2dc-2}, it is convenient to
employ a simplified asymptotic form of the complementary error functions. These are 
\cite{AbSt72,JaEmLo60}: ${\rm Erfc(z)}\approx z^{-1}\exp(-z^2)$. This yields Eq.
\eqref{2dc-3} as follows
\begin{multline}\label{2dc-7}
   R_k(t)\approx
    \frac{ \exp\left(-\frac{\alpha}{4t}\right)}{2\left(\half\alpha^{1/2}t^{-1/2}-i\beta^{1/2}t^{1/2}\right)}
    +
     \frac{\exp\left(-\frac{\alpha}{4t}\right)}{2\left(\half\alpha^{1/2}t^{-1/2}+i\beta^{1/2}t^{1/2}\right)} \\
     =
     \frac{2\alpha^{1/2}t^{-1/2} \exp(-{\alpha}/{4t})}
     {\left(\alpha t^{-1}+4\beta t\right)} 
     =\frac{(1-i)\sqrt{2a^2/t}\exp({ia^2}/{4t})}{-ia^2/t-4ik^l\omega t}.
\end{multline}
Note that $a^2/t=2m y^2/\hbar t$ becomes a quantum scaling parameter of the comb.

\begin{figure}[h!]
 \begin{center}
 \includegraphics[width=6cm]{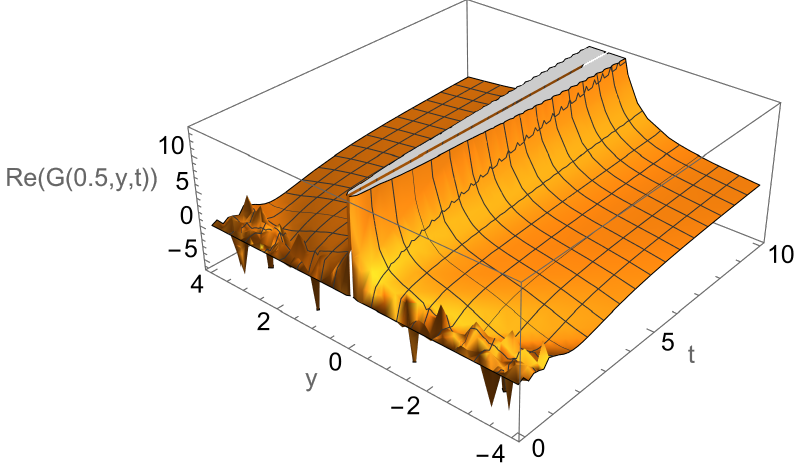}  \includegraphics[width=6cm]{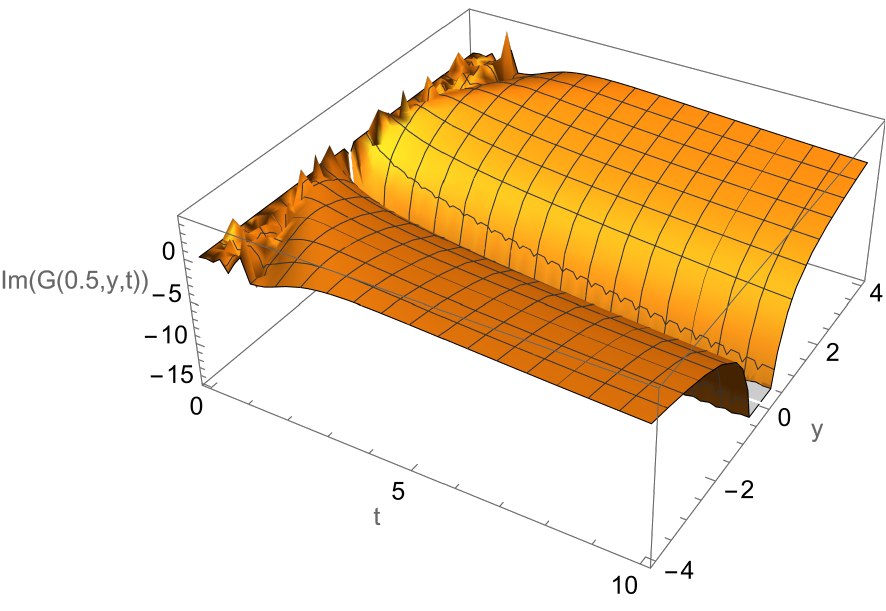}
 \end{center}
 \caption{(Color online) The 3D plots for \(G(\clE,y,t)\) vs $(y,t)$ for $\clE=0.5$ 
 and l=3. We used $N=100$,  $\omega=2\pi$, $m=T=\clB=\hbar=1$. Left panel: 
 real part of $G(\clE,y,t)$; right panel: 
 imaginary part of $G(\clE,y,t)$.} Explicit oscillations of iso-lines in the vicinity 
 $y=0\pm \epsilon$ indicate time crystal on the backbone. Strong fluctuations at small 
 initial times are according  to the exponential $\exp(i{a^2}/{4t})$ 
 in Eq. \eqref{2dc-8}. Symmetrical finger's dynamics should be admitted, as well.
 \label{fig:G_e_t_y}
\end{figure}

Eventually, we obtain the Green function of the comb 
\begin{equation}\label{2dc-8}
    G(\clE,y,t)=\frac{-(1+i)\hbar}{\sqrt{2\pi T\clB}}\sum_{k=-\infty}^{\infty} 
    \frac{\sqrt{2a^2/t}\exp(i{a^2}/{4t})}
    {(-ia^2/t-4ik^l\omega t)(\sqrt{k^l}+{\clE}/{\sqrt{\omega}})}.
\end{equation}
The singularities here are due to the equation: $\frac{my^2}{2t^2}=k^l\hbar\omega$.
The 3D plot of the Green function with the singularities is shown in Fig. \ref{fig:G_e_t_y}
However, when $\hbar\omega>my^2/2T^2$, that is, $y^2<2\hbar\omega T^2/m$, there are no 
resonances and the summation in Eq. \eqref{2dc-8} is convergent.


\section{Summary}\label{summary}

In this work, we have addressed the formulation of the initial-value problem
for dynamical equations with memory.
Anomalous transport in comb geometry that describes non-Markov processes 
along the backbone both for classical diffusion and quantum mechanics has been considered. 
These situations of the non-Markov processes, described by the backbone Green function, 
are controlled by the Riemann-Liouville fractional derivative. Considering these cases of anomalous 
transport, we have observed two results,
which are new in the field of fractional calculus of the comb model.
The first main result is a formulation of fractional quantum mechanics 
in terms of the Marchaud fractional derivative. The latter enables periodic solution 
in non-Markovian quantum dynamics in terms of time crystals, which is the second main result.

\textit{(i)} The first result deals with developing a rigorous procedure for shifting 
the low limit of  
Riemann-Liouville integration from zero to minus infinity: $t_0=0 \rightarrow t_0=-\infty$.
It has been done by a chain of transformation in Eq. \eqref{fa-1} with the inverse Wick
rotation of the imaginary axis to the real one, which eventually yields
$\pRL^{\half}_{[0,t]}f(t)\Rightarrow \pRL^{\half}_{[-\infty,t]}\psi(t)\equiv \clD^{\half}_t\psi(t)$.
An important point of the development here is that this rigorous procedure of shifting 
the low limit of integration to negative infinity makes it possible to replace 
the Riemann-Liouville fractional derivative by the Marchaud fractional derivative, 
kipping the initial conditions being unchanged.

\textit{(ii)} This mathematical development for fractional calculus has been applied 
to both anomalous diffusion and quantum mechanics in the comb model. We have found that
the relaxation process in classical kinetics is robust and does not permit any
new periodic solutions. 
The situation has changed drastically in the quantum mechanics of
the quantum comb. In the framework of some inhomogeneous Schr\"odinger equation with 
time fractional Marchaud derivative, we have observed two different kinds of solution, 
presenting them in the form of continuous and discrete Fourier transformations. 
The drastic difference between the dynamical solutions is established and shown in 
Figs.~\ref{fig:ML} and \ref{fig:Sigma}. This difference between monotonic 
relaxation and periodic repetitions\footnote{As demonstrated in the 
framework of the developed approach, this periodicity realizes naturally
 for the initial conditions in the form of the eigenfunctions 
of the backbone Hamiltonian. In the case of arbitrary initial conditions, the quasi-periodic 
quantum evolution \cite{besicovitch,bohr} depends on the spectral properties of 
the system \cite{wigner,dyson},
This issue also relates to  quantum revivals \cite{robinett} and 
quantum Poincare recurrences \cite{schulman}, see also discussion in \cite{Io2016,Io2021}.}
is a fundamentally new result in the quantum comb model,
which represents a periodic solution whose non-decaying behavior 
bears the structural signatures of a quantum time crystal.

In conclusion,  in this work, we have addressed the formulation of the initial-value 
problem for dynamical equations with memory
It is shown that a distinct 
class of solutions can be obtained by rigorously setting the initial condition, 
formulated by fractional integration, at negative infinity ($t\rightarrow -\infty$) 
instead of a finite time moment. 
Mathematically, this leads to the challenge of correctly implementing causality
in dynamical equations. This issue has been resolved by assuming a small, finite real part
to the integration parameter in the Laplace/Fourier domain, then letting this part to
zero in the final expression. In the quantum comb model, 
this approach uncovers non-trivial periodic solutions that are fundamentally absent under 
relaxation quantum processes in the standard/conventional formulation of fractional time solutions. 
We demonstrate these history-based states within a comb geometry, which yields 
a periodic solution whose non-decaying behavior 
bears the structural signatures of a quantum time crystal.

\begin{appendix}

\section{Fractional differentiation of periodic functions}
\label{app-A}

Consider fractional calculus as an example of fractional differentiation of periodic functions. 
This issue has attracted some attention in the form of non-existence of periodic 
solutions in fractional-order dynamical systems \cite{Kaslik2012,Io2023}. 
It has been shown in the framework of the Mellin transform consideration that fractional 
differentiation of periodic functions destroys their periodicity.  
The result was obtained for the Caputo, Riemann-Liouville and Gr\"{u}nwald-Letnikov 
definitions of fractional-order derivatives
\cite{Kaslik2012}
An alternative approach has been suggested in Ref. \cite{Io2023} for the  Riemann-Liouville 
integration and is presented here.
Any periodic function $g(t)$ of the period $T$, such that $g(t+T)=g(t)$,
can be presented in the form of its Fourier series
\begin{equation}\label{ch2_1-RL-1}
g(t)=\sum_{l=-\infty}^{\infty}g_l e^{i\bar{l}t}\, , \quad
g_l=\frac{1}{T}\int_0^Tg(t)e^{-i\bar{l}t}dt\, ,
\quad \bar{l}=2\pi l/T\, .
\end{equation}
Therefore, $g(t)$ is determined by its Fourier image $g_l$ if the Fourier series 
\eqref{ch2_1-RL-1} converges. In particular, the $n$-th derivative is a periodic 
function, determined by $\bar{l}^ng_l$ as the convergence of 
$g^{(n)}(t)=\tfrac{d^ng(t)}{dt^n}$ in Eq. \eqref{ch2_1-RL-1}. 
Therefore, to define periodicity or non-periodicity of the fractional 
integro-differentiation of $g(t)$, one considers the exponential
$\exp[2\pi i lt/T]$ only.

Note that the Caputo and Riemann-Liouville  
fractional derivatives are regularizations of the fractional derivative 
\begin{equation}\label{ch2_1-RL-2}
\fourIdx{}{a+}{\mu}{t}{\cal D}f(t)
=\frac{1}{\Gamma(\mu)}
\int_{a}^{t}(t-\tau)^{-\mu-1}f(\tau)\,d\tau,
\end{equation}
where we take $a=0$.
Therefore, taking $n-1<\mu<n$ and $\nu=n-\mu$, and dropping out the integer 
part of the derivative from the consideration, 
we arrive at the Riemann-Liouville  fractional integration of the exponential
$f(t)=e^{i\bar{l}\tau}$,
\begin{equation}\label{ch2_1-RL-3}
\fourIdx{}{0}{-\nu}{t}{\cal D}f(t)\equiv
I_{0+}^{\nu}f(t) =
\frac{1}{\Gamma(\nu)}
\int_{0}^{t}(t-\tau)^{\nu-1}e^{i\bar{l}\tau}\,d\tau.
\end{equation}
To treat this integral, we use the Laplace transform of the convolution integral, 
and we present it in the form of the identity
\begin{equation}\label{ch2_1-RL-4}
I_{0+}^{\nu}e^{i\bar{l}t}=\mathcal{L}^{-1}
\left\{\mathcal{L}\left[I_{0+}^{\nu}e^{i\bar{l}t}\right]\right\} 
=\frac{1}{2\pi i}\int_C\frac{s^{\nu}e^{st}}{s-i\bar{l}}ds=
t^{-\nu}E_{1,1-\nu}\left(i\bar{l}t\right)\, ,
\end{equation}
where the last line is the integral representation of the two-parameter
Mittag-Leffler function $E_{\alpha,\beta}(z)$, \cite{BaEr53}.
Taking into account that $1-\nu=\{\mu\}$ is the fractional part of $\mu$,
and presenting the  Mittag-Leffler  function as a superposition of the real and 
imaginary parts, we  obtain
\begin{multline}\label{ch2_1-RL-5}
E_{1,\{\mu\}}\left(i\bar{l}t\right)=\sum_{k=0}^{\infty}\left[
\frac{\left(i\bar{l}t\right)^{2k}}{\Gamma(2k+\{\mu\})}
+\frac{\left(i\bar{l}t\right)^{2k+1}}{\Gamma(2k+1+\{\mu\})} \right]\\
=E_{2,\{\mu\}}\left(-\bar{l}^2t^2\right)+
i\bar{l}tE_{2,1+\{\mu\}}\left(-\bar{l}^2t^2\right)\, .
\end{multline}
Eventually, we show that the Riemann-Liouville fractional integration destroys 
the periodicity of periodic functions. Therefore, both the Caputo and 
Riemann-Liouville fractional derivatives act in the same non-periodic way.


\section{Inverse Fourier transformation}\label{app-B}

\begin{figure}[h!]
 \begin{center}
 \includegraphics[width=8cm]{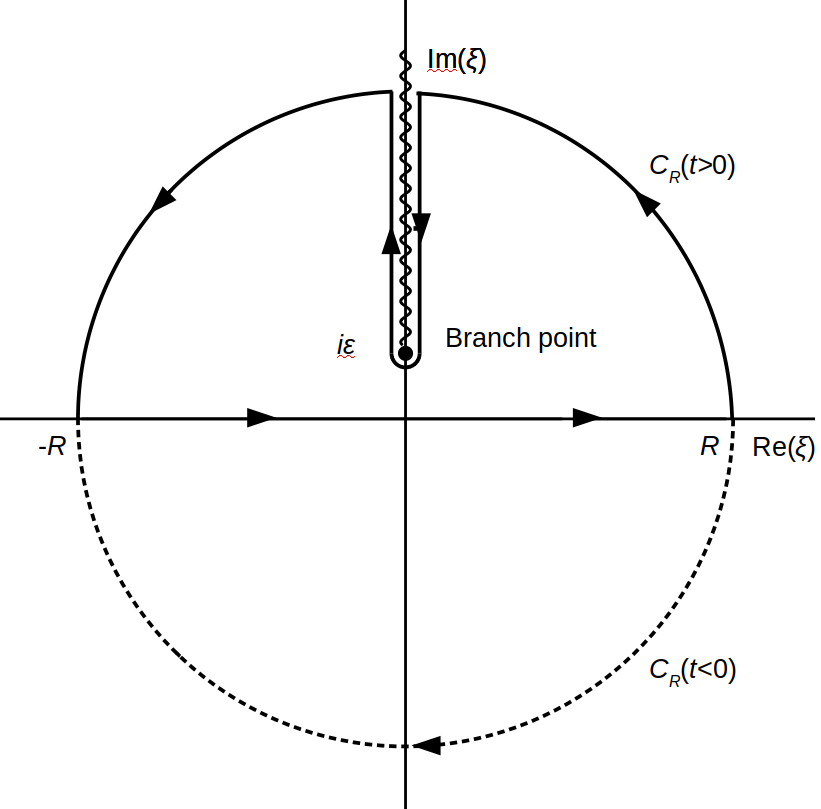}
 \end{center}
 \caption{Contour of integration in complex plane.}\label{fig:2}
\end{figure}

We calculate the inverse Fourier transform in Eq. \eqref{fa-1}
\begin{equation}\label{app-B-1}
I(t)=\frac{1}{2\pi}\int_{-\infty}^{\infty} (i\xi)^{-\nu} e^{i\xi (t-t')} \, d\xi .
\end{equation}
To relate the result of $I(t)$ to the ``initial time'' at negative infinite, 
we reformulate the integration by analogy with Landau damping \cite{Lanlif10}, that is 
$i\xi\rightarrow \varepsilon +i\xi$ with $\vep>0$. Then we have
\begin{equation}\label{app-B-2}
I(t)=\frac{1}{2\pi}\int_{-\infty}^{\infty} (\vep+i\xi)^{-\nu} e^{i\xi (t-t')} \, d\xi 
\end{equation}
with $0<\nu<1$.
Performing the analytical continuation in the complex plane $z=\xi+i\eta$,
for $t<0$, we have $I(t<0)=0$ in the lower half-plane according to the Cauchy integral 
theorem \cite{SvTi74}.
 For $t>0$, in the upper half-plain we use  contour integration, shown in Fig.~\ref{fig:2}.
Therefore, the contour integration is
\begin{equation}\label{app-B-3}
    \int_C=\int_{-R}^R+\int_{C_R}+\int_{iR}^{i\vep}+\int_{C_{\delta}}+\int_{i\vep}^{iR}
    +\int_{C_{-R}}=0,
\end{equation}
when $R\rightarrow\infty$ and $\delta\rightarrow 0$. The integrals over the large outer arcs 
$C_{\pm R}$
vanish by Jordan's Lemma \cite{SvTi74} and the integral over the tiny circle$C_{\delta}$  
around the branch point $i\vep$ vanishes according to the limit $\lim_{\delta\to 0}\delta^{1-\nu}=0$.
Then, from \eqref{app-B-3} we obtain
\begin{equation}\label{app-B-4}
    I(t>0)=-\frac{1}{2\pi}\left[\int_{\infty}^{\vep}+\int_{\vep}^{\infty}\right],
\end{equation}
which is integration along the two branches of the brach cut.
In the right-hand side cut: with $\Re\, z=0^+$, the argument of $iz+\vep=-\eta+\vep$ is $\pi$,
which for $\eta>\vep$ yields $(y-\vep)^{-\nu}e^{-i\pi\nu}$ 
(seeing the argument of $iz$ after Wick's rotation).
In the left-hand side cut: with $\Re\, z=0^-$, the argument of $iz+\vep=-\eta+\vep$ is $-\pi$,
which for $\eta>\vep$ yields $(y-\vep)^{-\nu}e^{i\pi\nu}$.
Then $I(t)$ reads
\begin{multline}\label{app-B-5}
    I(t>0)=-\frac{1}{2\pi}\int_{\vep}^{\infty}e^{-\eta t}(\eta-\vep)^{-\nu}
    [-e^{-\pi i}    +e^{\pi i}]d(i\eta)
       \\
=    \frac{\sin(\nu\pi)}{\pi}e^{-\vep t}\int_0^{\infty}y^{-\nu}e^{-y t}dy =
    \frac{\sin(\nu\pi)}{\pi}e^{-\vep t}t^{\nu-1}\Gamma(1-\nu).
\end{multline}
Taking into account that $\Gamma(\nu)\Gamma(1-\nu)=\pi/\sin(\nu\pi)$ \cite{JaEmLo60}, we eventually obtain
\begin{equation}\label{app-B-6}
    I(t)=\frac{t^{\nu-1}}{\Gamma(\nu)}e^{-\vep t}\Theta(t),
\end{equation}
where $\Theta(t)$ is the Heaviside step function.

\%

\section{Analytical properties of spikes}\label{app-C}

To uncover the analytical structure of these periodic spikes, the discrete sum can 
be transformed into a continuous integral representation via the following sequence:
\begin{align}\label{reg-2}
    \Sigma_\clE(t) &= \sum_{k=-\infty}^{\infty} \int_{-\infty}^{\infty} 
    \frac{e^{i\theta\omega t}}{\sqrt{\theta\omega} + \clE} \delta(\theta - k) \, d\theta 
    \nonumber \\
    &= \frac{1}{2\pi} \int_{-\infty}^{\infty} \sum_{k=-\infty}^{\infty} 
    \int_{-\infty}^{\infty} \frac{e^{i\theta\omega t}}{\sqrt{\theta\omega} + \clE} 
    e^{-iu(\theta - k)} \, d\theta \, du \nonumber \\
    &= \sum_{n=-\infty}^{\infty} \int_{-\infty}^{\infty} \delta(u - 2\pi n) 
    \int_{-\infty}^{\infty} \frac{e^{i\theta(\omega t - u)}}{\sqrt{\theta\omega} + \clE} \, 
    d\theta \, du.
\end{align}
Here, we utilized the inverse Fourier integral representation of the Dirac delta 
function alongside the Poisson summation formula
\[
\sum_{k=-\infty}^{\infty} e^{iuk} = 2\pi \sum_{n=-\infty}^{\infty} \delta(u - 2\pi n). 
\]
Direct integration with respect to $u$ introduces a dimensionless shifted phase parameter 
defined as $\clT_n(\omega t) = \omega t - 2\pi n = \omega(t - nT)$. 
The remaining integration with respect to $\theta$ corresponds to the standard 
integral representation of the two-parameter Mittag-Leffler function \cite{BaEr53}:
\begin{equation}\label{reg-3}
    \int_{-\infty}^{\infty} \frac{e^{i\theta \clT_n(\omega t)}}{\sqrt{\theta\omega} + \clE} 
    \, d\theta = 
    \frac{2\pi \sqrt{i}}{\sqrt{\omega \clT_n(\omega t)}} E_{\half,\half}
    \left(-\frac{\clE}{\sqrt{\omega}}\sqrt{i\clT_n(\omega t)}\right).
\end{equation}
Summing over all periodic replicas yields the exact closed-form expression for 
$\Sigma_e(t)$. Combining this result with the prefactors in Eq.~\eqref{qtc-5} 
causes the fundamental frequency $\omega$ to scale out naturally, expressing 
the evolution operator $\hat{U}_e(t)$ for the $e$-th eigenstate as a sum of 
retarded temporal blocks:
\begin{equation}\label{reg-4}
    \hat{U}_\clE(t) = \sum_{n=-\infty}^{\infty} 
    \frac{-i2\pi \hbar}{\sqrt{i\clB(t-nT)}} E_{\half,\half}\left(-\clE \sqrt{i(t - nT)}\right).
\end{equation}

The ``resonant'' conditions defined by $\clT_n(\omega t)=0$ at the periodic 
driving times $t=nT$ generate a Dirac-like comb structure consisting of 
singular spikes of infinite amplitudes. To regularize these singularities and 
render the amplitudes finite for physical or numerical interpretation, 
we introduce a regularization parameter framework using a characteristic function
$\chi(\clT)$, which equals $\epsilon\ll 1$ for $\clT=0$ and is zero otherwise. 
Consequently, the regularized evolution operator $\hat{U}_e(t)$ with finite 
spike heights can be modeled in terms of the shifted time intervals as:
\begin{equation}\label{reg-5}
    \hat{U}_\clE(t) = \sum_{n=-\infty}^{\infty} 
    \frac{2\pi\hbar} {\sqrt{i\clB[t-nT + \chi_{\vep}(\clT)]}} 
    E_{\half,\half}\left(-\clE\sqrt{i(t - nT)}\right).
\end{equation}

\end{appendix}

\bibliography{T-Crystal}

\end{document}